\documentclass[twocolumn, doublespace, 12pt fonts]{aastex6}
\usepackage{amsmath}
\usepackage{graphicx}
\usepackage{bm}
\usepackage{epsf}
\usepackage{color}

\begin{document}
\title{Effects of Quark Matter Symmetry Energy on Rotating Quark Stars}

\author{Zixuan Su$^{1}$}
\author{Xuhao Wu$^{1}$}\email{wuhaoysu@ysu.edu.cn}
\author{Pengcheng Chu$^{2}$}\email{kyois@126.com}
\author{Min Ju$^{3}$}
\email{jumin@upc.edu.cn}
\author{He Liu$^{2}$}\email{liuhe@qut.edu.cn}
\affil{
	$^{1}$Key Laboratory for Microstructural Material Physics of Hebei Province, School of Science, Yanshan University, Qinhuangdao, 066004, China\\
	$^{2}$The Research Center for Theoretical Physics, Science School, Qingdao University of Technology, Qingdao 266033, China\\
	$^{3}$School of Science, China University of Petroleum (East China), Qingdao 266580, China
}

\begin{abstract}
The symmetry energy of quark matter plays an important role in determining the equation of state (EOS) of strange quark matter,
and its influence may become more evident in rapidly rotating strange quark stars.
We employ the confined-isospin-density-dependent-mass (CIDDM) model to construct EOSs with different symmetry energy 
and calculate the properties of rotating strange quark stars using fully relativistic stellar structure calculations.
We find that increasing the symmetry-energy strength from DI-70 to DI-85, DI-400 and DI-3500 leads to a stiffer EOS and consequently increases the maximum mass, stellar equatorial radius, and moment of inertia of the corresponding configurations. 
These differences become more pronounced for rapidly rotating stars, 
for which centrifugal deformation provides additional support and significantly modifies the stellar mass and radius.
We investigate whether rotational deformation can shift the mass-radius relation of quark-star configurations into observationally allowed regions, and determine the corresponding range of polar-to-equatorial radius ratios.
These results demonstrate that the macroscopic properties of rotating strange quark stars are sensitive to the underlying quark matter EOS 
and suggest that future observations may help constrain the symmetry energy properties of dense quark matter.
\end{abstract}


\section{Introduction}

Compact stars provide unique laboratories for probing strongly interacting matter at supra-nuclear densities and low temperatures, 
conditions unattainable in terrestrial experiments~(\citealt{2004Sci...304..536L, 2005PrPNP..54..193W, 2025RvMP...97d5007C}).
Although neutron stars successfully explain most currently observed compact objects, the composition of matter at supra-nuclear densities remains one of the central open questions in nuclear physics and astrophysics~(\citealt{2018RPPh...81e6902B}).
\citealt{1984PhRvD..30..272W} proposed that compact stars could be composed entirely of deconfined up, down, and strange quark matter, constructing strange quark stars.

The equation of state (EOS) is the fundamental link between microscopic interactions and the macroscopic structure of compact stars. 
It determines the pressure support against gravity and therefore governs observable quantities such as the maximum mass, stellar radius, moment of inertia, tidal deformability, and rotational stability~(\citealt{2001ApJ...550..426L, 2004Sci...304..536L, 2005ApJ...629..979L}). 
Different descriptions of dense quark matter lead to substantially different EOSs and consequently different predictions for the properties of strange quark stars~(\citealt{2005ApJ...629..969A, 2005PrPNP..54..193W}). 
In recent years, precise mass measurements of massive pulsars PSR J1614-2230~(\citealt{2010Natur.467.1081D, 2018ApJS..235...37A}), PSR J0348+0432~(\citealt{2013Sci...340..448A}), and PSR J0740+6620~(\citealt{2020NatAs...4...72C, 2021ApJ...915L..12F}), 
mass-radius measurements from the Neutron Star Interior Composition Explorer (NICER) for several millisecond pulsars, 
including PSR J0030+0451~(\citealt{2019ApJ...887L..24M, 2019ApJ...887L..21R, 2024ApJ...961...62V}), PSR J0740+6620~(\citealt{2021ApJ...918L..28M, 2021ApJ...918L..27R, 2024ApJ...974..294S}), PSR J0437-4715~(\citealt{2024ApJ...971L..20C}), PSR J1231-1411~(\citealt{2024ApJ...976...58S}) and PSR J0614-3329~(\citealt{2025ApJ...995...60M, 2026arXiv260900965M}), 
and gravitational-wave detections from compact binary merger event GW170817~(\citealt{2017PhRvL.119p1101A, 2018PhRvL.121p1101A}) have imposed increasingly stringent constraints on viable EOS models.
These observational advances make it particularly important to understand how microscopic properties of quark matter are reflected in observable stellar characteristics.

Among the remaining uncertainties of quark matter, 
the isospin dependence of quark interactions plays an important role in determining the EOS. 
This effect is commonly characterized by the quark matter symmetry energy, 
which describes the energy variation associated with isospin asymmetry~(\citealt{2005PhR...411..325S, 2010JPhG...37h3101D}). 
Compared with the symmetry energy of nuclear matter, which has been widely studied~(\citealt{2016PrPNP..91..203B, 2017arXiv170804433C}), the symmetry energy of deconfined quark matter remains much less constrained both theoretically and experimentally. 
The confined-isospin-density-dependent-mass (CIDDM) model~(\citealt{2006PhLB..633..314P, 2008PhRvC..77f5807P}) was developed as an extension of the confined-density-dependent-mass (CDDM) model~(\citealt{1981ZPhyC...9..271F}) by introducing isospin dependence into the effective quark-quark interaction.
It provides a convenient framework for investigating this problem by incorporating density-dependent quark confinement together with isospin-dependent interactions.
Subsequent studies have shown that different parameterizations of the CIDDM model can produce quark matter EOSs with substantially different symmetry-energy strengths and corresponding stellar properties~(\citealt{2014ApJ...780..135C, 2026EPJC...86..531C}).

While previous studies have extensively investigated the influence of the symmetry energy on the EOS and static strange quark stars~(\citealt{2014ApJ...780..135C, 2026EPJC...86..531C}), 
much less attention has been paid to its impact on rapidly rotating configurations. 
Rotation is not merely an additional degree of freedom but an important mechanism that modifies the equilibrium structure of compact stars through centrifugal support~(\citealt{1967ApJ...150.1005H, 1994ApJ...422..227C, 1995ApJ...444..306S}). 
\citealt{2026A&A...706A.132W} investigated the symmetry-energy effect on rotating neutron stars using a unified EOS. 
They found that the symmetry energy can increase the maximum mass and stellar radius, modify the internal mass distribution, and affect the moment of inertia and limiting spin frequency.
More importantly, these rotational effects depend sensitively on the underlying EOS and therefore may amplify the differences produced by different symmetry-energy parameterizations~(\citealt{2017LRR....20....7P}). 
Consequently, rapidly rotating strange quark stars provide an excellent laboratory for exploring how microscopic quark interactions are manifested in macroscopic observables.

In this work, we investigate the influence of quark matter symmetry energy on the global properties of static and uniformly rotating strange quark stars within the framework of the CIDDM model. 
Since the NICER mass-radius constraints are obtained for rotating millisecond pulsars, rotational deformation should in principle be treated consistently with the measured spin frequency of each source. 
In the present work, however, we use the polar-to-equatorial radius ratio $R_p/R_e$ as a convenient parameterization of rotational deformation and determine the deformation required for a given EOS sequence to overlap the observational regions.
These ratios should therefore be regarded as phenomenological measures of the deformation required for consistency with the observations, rather than as direct measurements of the spin-induced deformation of individual sources.
Several representative parameter sets with different symmetry-energy strengths are adopted to construct the corresponding EOSs, 
and equilibrium configurations are calculated using fully relativistic rotating stellar models. 
We compare the mass-radius relations, moments of inertia, and rotational properties predicted by different EOSs, 
with particular emphasis on how rotation enhances the structural differences induced by the symmetry energy. 

This paper is organized as follows: Section~\ref{sec:2} briefly introduces the CIDDM model and the numerical method adopted for rotating strange quark stars. 
Section~\ref{sec:3} presents the numerical results and discusses the influence of the symmetry energy on both static and rotating stellar configurations. 
Finally, Section~\ref{sec:4} summarizes our main conclusions.

\section{Theoretical Framework}
\label{sec:2}
\subsection {The CIDDM Model}
\label{sec:2.1}
The CIDDM model is constructed to incorporate phenomenological features associated with quark confinement, asymptotic freedom, and isospin symmetry. 
The effective mass of quark flavor $q~(q=u,d,s)$ is written as
\begin{eqnarray}
\label{eq:qmass}
	m_q &=& m_{q_0} + m_I + m_{\mathrm{iso}} \nonumber \\
	&=& m_{q_0} + \frac{D}{n_B^z} - \tau_q \delta D_I n_B^\alpha e^{-\beta n_B},
\end{eqnarray}
where $m_{q_0}$ is the current quark mass, and $n_B$ is the baryon number density.
The second term $m_I$ represents the density-dependent interaction mass associated with quark confinement, 
while the last term introduces the isospin dependence of the effective quark mass.
Here, $D$ and $z$ characterize the density-dependent confinement term, 
whereas $D_I$, $\alpha$, and $\beta$ determine the strength and density dependence of the isospin-dependent contribution.
The isospin quantum number is defined as \(\tau_u=1\),\(\tau_d=-1\) and \(\tau_s=0\).
In this work, $D_I$ is taken as the primary parameter controlling the strength of the quark matter symmetry energy, 
while $D$ is determined together with the other model parameters to satisfy the stability requirements of strange quark matter.
The isospin asymmetry $\delta$ of quark matter is defined as
\begin{eqnarray}
	\delta=3\frac{n_{d}-n_{u}}{n_{d}+n_{u}},
\end{eqnarray}%
where $n_{u}$ and $n_{d}$ are the number densities of $u$ and $d$ quarks, respectively. 
With this definition, $\delta=0$ corresponds to isospin-symmetric $ud$ quark matter.

For three-flavor $uds$ strange quark matter (SQM), the baryon number density is given by 
\begin{eqnarray}
n_B = (n_\text{u} + n_\text{d} + n_\text{s}) / 3,
\end{eqnarray}
where the number density of each quark flavor is related to its Fermi momentum through
\begin{eqnarray}
	n_{i}=\frac{g_{i}}{2\pi^{2}}\int_{0}^{\nu_{i}}k^{2}\,dk
	=\frac{\nu_{i}^{3}}{\pi^{2}},
\end{eqnarray}%
here, \(g_i = 6\) denotes the degeneracy factor of quark matter, and \(\nu_{i}\) (\(i = \text{u}, \text{d}, \text{s}\)) represents the Fermi momenta of quarks of different flavors. 
For a given baryon density, the Fermi momenta of the $u$ and $d$ quarks can be expressed in terms of the isospin asymmetry as
\begin{eqnarray}
	\nu_{u}&=&(1-\delta/3)^{\frac{1}{3}}\nu, \nonumber\\
	\nu_{d}&=&(1+\delta/3)^{\frac{1}{3}}\nu,
\end{eqnarray}%
where $\nu$ denotes the Fermi momentum of isospin-symmetric $ud$ quark matter. 

The expression for the total energy density of SQM can also be derived accordingly:
\begin{eqnarray}
	\varepsilon_{uds} &=& \frac{g}{2\pi^{2}}\int_{0}^{\left(1-\frac{\delta}{3}\right)^{\frac{1}{3}}\nu} \sqrt{k^{2}+m_{u}^{2}}\,k^{2}\,dk \nonumber\\
	&+& \frac{g}{2\pi^{2}}\int_{0}^{\left(1+\frac{\delta}{3}\right)^{\frac{1}{3}}\nu} \sqrt{k^{2}+m_{d}^{2}}\,k^{2}\,dk \nonumber\\[4pt]
	&+& \frac{g}{2\pi^{2}}\int_{0}^{\nu_{s}} \sqrt{k^{2}+m_{s}^{2}}\,k^{2}\,dk,
\end{eqnarray}%
The chemical potential of particles in SQM can be obtained as:
\begin{eqnarray}
	\mu_{i} = \frac{d\varepsilon}{d n_{i}} 
	&=& \sqrt{\nu_{i}^{2}+m_{i}^{2}} 
	 + \sum_{j} n_{j} \frac{\partial m_{j}}{\partial n_{B}} \frac{\partial n_{B}}{\partial n_{i}} \, f\!\Bigl(\frac{\nu_{j}}{m_{j}}\Bigr) \nonumber\\[2pt]
	&& + \sum_{j} n_{j} \frac{\partial m_{j}}{\partial\delta} \frac{\partial\delta}{\partial n_{i}} \, f\!\Bigl(\frac{\nu_{j}}{m_{j}}\Bigr),
\end{eqnarray}%
with
\begin{eqnarray}
	f(x)=\frac{3}{2x^{3}}\Bigl[x\sqrt{x^{2}+1}+\ln\!\bigl(x+\sqrt{x^{2}+1}\bigr)\Bigr].
\end{eqnarray}%
Analogous to the chemical potential of quark matter, given the effective masses associated with isospin and particle number, corresponding additional terms also appear in the expression for the pressure of strange quark matter, which can be written as:
\begin{eqnarray}
	P &=& -\epsilon + \sum_{j=u,d,s,e} n_{j}\mu_{j} \nonumber\\
	&=& -\Omega_{0} + \sum_{i,j=u,d,s,e} n_{i}n_{j}\frac{\partial m_{j}}{\partial n_{B}}\frac{\partial n_{B}}{\partial n_{i}} f\!\left(\frac{\nu_{j}}{m_{j}}\right) \nonumber\\
	\quad 
	&& + \sum_{i,j=u,d,s,e} n_{i}n_{j}\frac{\partial m_{j}}{\partial\delta}\frac{\partial\delta}{\partial n_{i}} f\!\left(\frac{\nu_{j}}{m_{j}}\right).
	\label{eq:22}
\end{eqnarray}
Here, \(-\Omega_0\) denotes the contribution from free particles, and an analytical expression for \(\Omega_0\) can be derived:
\begin{eqnarray}
	\Omega_{0} &=& -\sum_{j=u,d,s,e} \frac{g_{i}}{48\pi^{2}} \biggl[
	\nu_{i} \sqrt{\nu_{i}^{2} + m_{i}^{2}} \bigl(2\nu_{i}^{2} - 3m_{i}^{2}\bigr) \nonumber\\
	&& \quad + 3m_{i}^{4}\mathrm{arcsinh}\!\left(\frac{\nu_{i}}{m_{i}}\right)
	\biggr].
\end{eqnarray}\par

Following the conventional expansion of the energy per baryon around isospin-symmetric matter, 
the quark matter symmetry energy is defined as
\begin{eqnarray}
	E_{\mathrm{sym}}(n_{B},n_{s}) 
	&=& \frac{1}{2}\left.\frac{\partial^{2}(\varepsilon_{uds}/n_{B})}{\partial\delta^{2}}\right|_{\delta=0} \nonumber\\[4pt]
	&=& 
	\biggl[\frac{\nu^{2} + 18mD_I n_B^\alpha \mathrm{e}^{-\beta n_B}}{18\sqrt{\nu^2 + m^2}} \nonumber\\
	&& \quad + A + B\biggr]\frac{3n_{B}-n_{s}}{3n_{B}},
\end{eqnarray}%
with
\begin{eqnarray}
	A &=& \frac{9m^{2}}{2\nu^{2}\sqrt{\nu^{2}+m^{2}}} 
	\bigl(D_{I}n_{B}^{\alpha}\mathrm{e}^{-\beta n_{B}}\bigr)^{2},\\[4pt]  
	B &=& \frac{9}{4\nu^{3}}\biggl[\nu\sqrt{\nu^{2}+m^{2}}
	-3m^{2}\ln\!\Bigl(\frac{\nu\sqrt{\nu^{2}+m^{2}}}{m}\Bigr)\biggr]\nonumber\\
	&& \times \bigl(D_{I}n_{B}^{\alpha}\mathrm{e}^{-\beta n_{B}}\bigr)^{2},
\end{eqnarray}
where the mass term $m = m_{\text{u}0} + D / n_B^z=m_{\text{d}0} + D / n_B^z$ is defined,
with \(m_{\text{u}0} = m_{\text{d}0} = 5.5\ \text{MeV}\) and \(m_{\text{s}0} = 80\ \text{MeV}\).
The above expression shows explicitly that the symmetry energy receives contributions from both the kinetic and interaction sectors. 
In the CIDDM model, the isospin-dependent effective-mass term introduces additional contributions represented by $A$ and $B$, whose magnitudes depend on $D_I$, $\alpha$, and $\beta$.

Following previous CIDDM studies~(\citealt{2014ApJ...780..135C, 2026EPJC...86..531C}), we fix $\alpha=0.7$, $\beta=0.1~{\rm fm}^3$ and $z=1.8$ throughout this work.
The different parameter sets are then distinguished primarily by their values of $D_I$. 
while $D$ is selected to ensure that the resulting strange quark matter satisfies the required stability conditions.

\subsection {Rotating Strange Quark Stars}
Rotation provides an additional degree of freedom for investigating the macroscopic properties of strange quark stars. 
Centrifugal support modifies the stellar structure and produces an oblate configuration, 
with different equatorial and polar radii. 
For rapidly rotating configurations, we calculate the stellar equilibrium in full general relativity.
In this work, we employ the RNS (Rapidly Rotating Neutron Star) code (\citealt{1994ApJ...422..227C, 1995ApJ...444..306S, 1989MNRAS.237..355K}) to construct stationary, axisymmetric, and uniformly rotating strange quark-star configurations.
The RNS code solves the Einstein equations for rotating relativistic stars with a specified barotropic EOS $P(\varepsilon)$ introduced in Section~\ref{sec:2.1}. 

Because rotation deforms the star, we distinguish between the equatorial radius $R_e$ and polar radius $R_p$. 
The ratio $R_p/R_e$ is used to characterize the rotational deformation, with smaller values corresponding to more strongly deformed configurations.
In the present work, we consider the spherical limit $R_p/R_e=1.0$ and two increasingly oblate configurations with
$R_p/R_e=0.8, 0.6$. 
The angular velocity $\Omega$ corresponding to each equilibrium configuration is determined self-consistently by RNS.
The total angular momentum $J$ and angular velocity $\Omega$ are used to calculate the moment of inertia, $I = J/\Omega$.


\section{Numerical Results}
\label{sec:3}

\begin{table*}[tbp]
	\centering
	\caption{The parameters of different EOSs and the properties of supported static quark stars, including the surface density $n_\text{surf}$, energy per baryon and symmetry energy at quark star surface $E/n_B~(n_\text{surf})$ and $E_\text{sym}(n_\text{surf})$,  the maximum mass $M_{\max}$ and the corresponding radius $R_{\max}$, and the Kepler frequency $f_K(\max)$ of maximum mass star.
    \label{tab:QS}}
	\begin{tabular*}{\textwidth}{@{\extracolsep{\fill}} lcccccccccc @{}}
		\hline\hline 
     	Model & $D_I$ & $D$ & $n_\text{surf}$  & $E/n_B~(n_\text{surf})$ & $E_\text{sym}(n_\text{surf})$ &$M_{\max}$ & $R_{\max}$ & $f_K(\max)$ & $(M_{\max}/{R_{\max}^3})^{1/2}$ \\
        & (MeV $\cdot$ fm$^{3\alpha}$) & (MeV$\cdot$ fm$^{-3z}$)  & (fm$^{-3}$) & (MeV)  & (MeV)  & (${M}_{\odot}$) & (km) & (Hz) & (-) \\
		\hline
		DI-70  & 70 & 24.18 & 0.47 &  838.645 & 24.251 &    1.93 & 9.68 & 1795 & 0.0461\\
		DI-85  & 85 & 22.92 & 0.46 & 832.142 & 27.823 &    2.03 & 10.01 & 1750 &  0.0449\\
		DI-400 & 400 & 15.97 &  0.39 & 790.216 & 185.662 &    2.26 & 11.12 & 1577 & 0.0405\\
               DI-3500 & 3500 & 13.89 & 0.37 & 774.668 & 10216.204 &    2.35 & 11.58 & 1514  & 0.0389\\
		\hline
	\end{tabular*}
\end{table*}

\begin{figure}[htbp]
    \centering
    \includegraphics[width=0.5\textwidth]{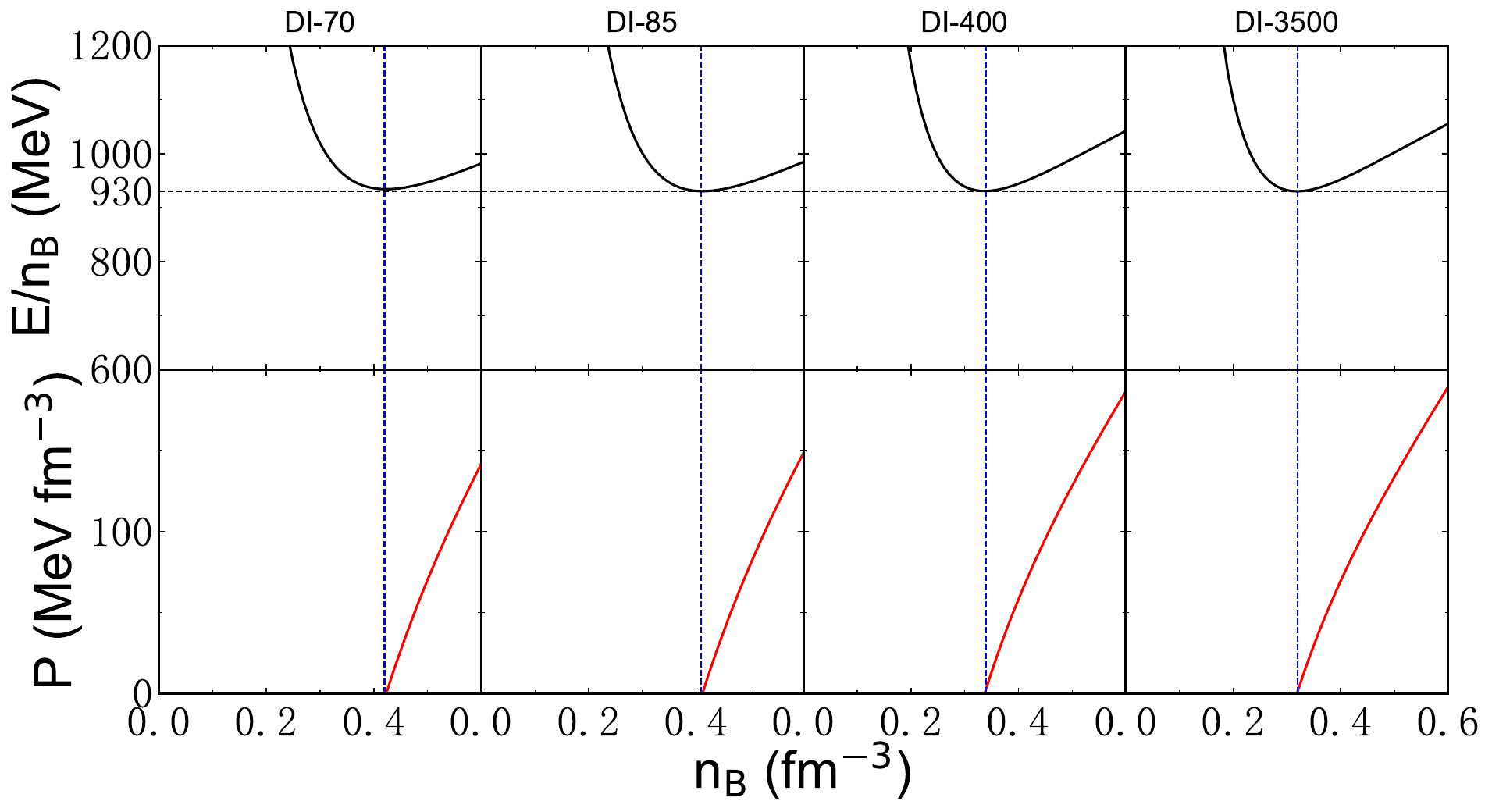}
     \includegraphics[width=0.5\textwidth]{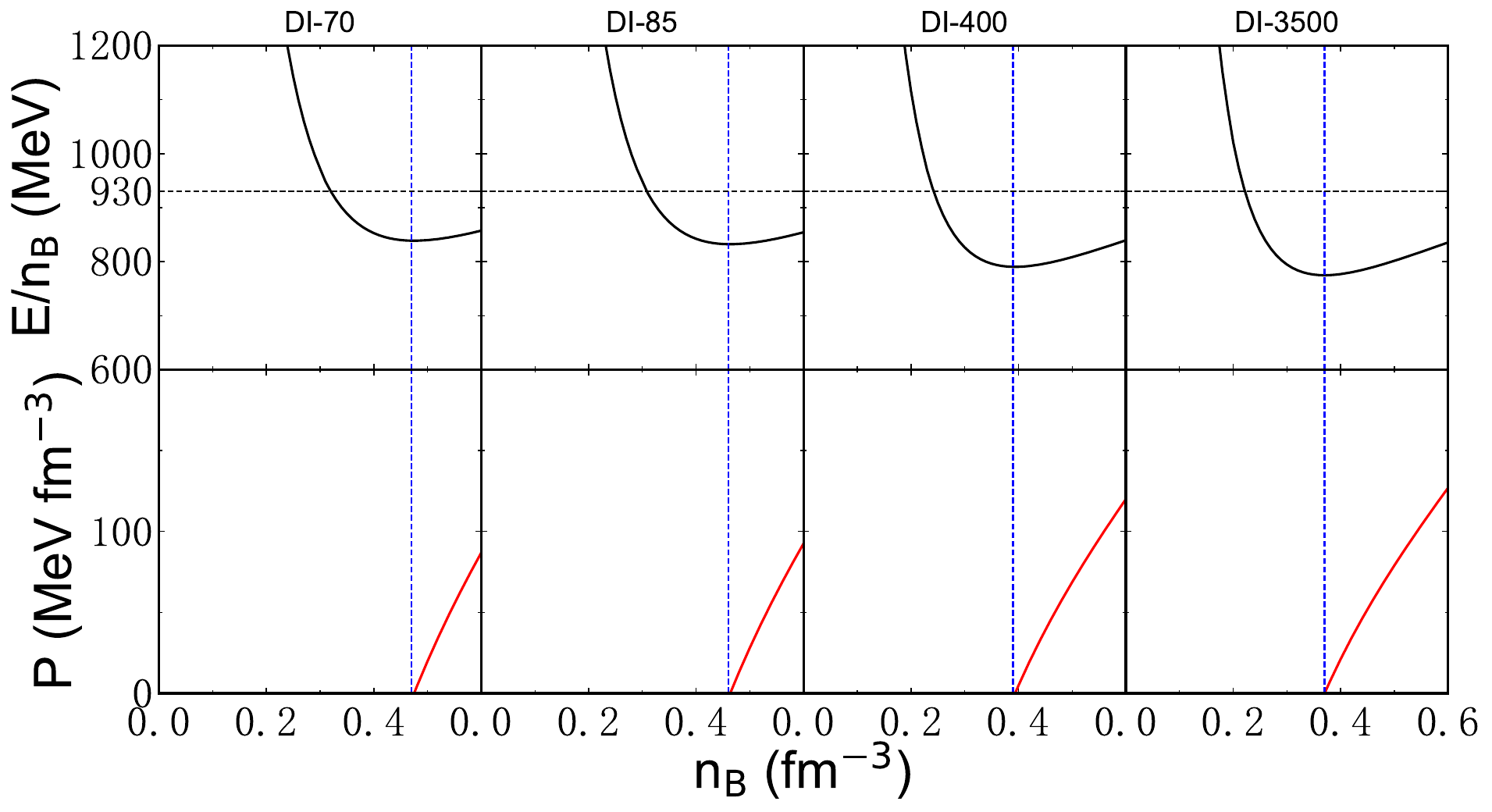}
    \caption{The energy per baryon and the corresponding pressure as functions of baryon number density for $ud$ quark matter and SQM for the DI-70, DI-85, DI-400, and DI-3500 parameter sets.}
    \label{fig:ea}
\end{figure}

We first select a set of CIDDM parameterizations with different strengths of the isospin-dependent interaction. 
The corresponding values of $D_I$ and the confinement parameter $D$ of parameter sets DI-70, DI-85, DI-400 and DI-3500 are summarized in Table~\ref{tab:QS}. 
DI-70, DI-85, and DI-400 with a moderate range of symmetry-energy strengths are used to investigate the systematic response of strange quark stars.
DI-3500 is included as an extreme case to examine whether the trend established at moderate $D_I$ remains valid for a very strong isospin-dependent interaction.
Figure~\ref{fig:ea} shows the energy per baryon and the corresponding pressure as functions of baryon number density for $ud$ quark matter and SQM.
With all the parameter sets DI-70, DI-85, DI-400 and DI-3500, the minimum energy per baryon $E/n_b$ of SQM is below 930 MeV, while that of two-flavor $ud$ quark matter remains above 930 MeV.
This satisfies the usual bulk stability criteria for absolutely stable strange quark matter relative to ordinary nuclear matter.
In the plot, the baryon density at which the pressure vanishes is indicated by a blue dashed line, 
the red curve depicts the pressure as a function of density, and the black solid line illustrates the variation of energy per baryon with baryon number density. 
The baryon number density corresponding to the minimum energy per baryon coincides exactly with that at the zero-pressure point, 
which corresponds to the surface of strange quark star.
The surface density $n_\text{surf}$ decreases with increasing symmetry energy controlled by parameter $D_I$.
A lower surface density implies a larger density interval within the star, allowing more quark matter to be contained and thereby increasing the stellar mass. 
For the present self-bound EOSs, the decrease in surface density is accompanied by an increase in the supported stellar mass.
As shown in Table~\ref{tab:QS}, the static strange quark star properties including surface density and surface symmetry energy are listed.
The extremely large symmetry energy on the surface of DI-3500 does not translate into a comparably large change in the bulk EOS. 
This is partly related to the reduced $u-d$ isospin asymmetry in the corresponding equilibrium configurations, which weakens the impact of the large symmetry-energy coefficient on the total energy.
On one hand, a larger symmetry energy increases the energetic cost of $u-d$ isospin asymmetry and generally leads to a stiffer EOS.
On the other hand, a larger symmetry energy also modifies the energy density and the pressure-density relation, allowing the zero-pressure condition to be reached at a lower density.
Larger symmetry energy modifies both the stiffness of the EOS and the surface density of the self-bound matter. 
In the parameter sets considered here, the resulting decrease in surface density and increase in pressure support both contribute to a larger maximum mass.
The Kepler frequency decreases from DI-70 to DI-3500, following the overall trend of the characteristic compactness $({M}/{R^3})$. This behavior is consistent with the approximate scaling of the mass-shedding frequency with $f_K \propto (\frac{M}{R^3})^{\frac{1}{2}}$.

\begin{figure}[hptb]
	\centering
	\includegraphics[width=0.5\textwidth]{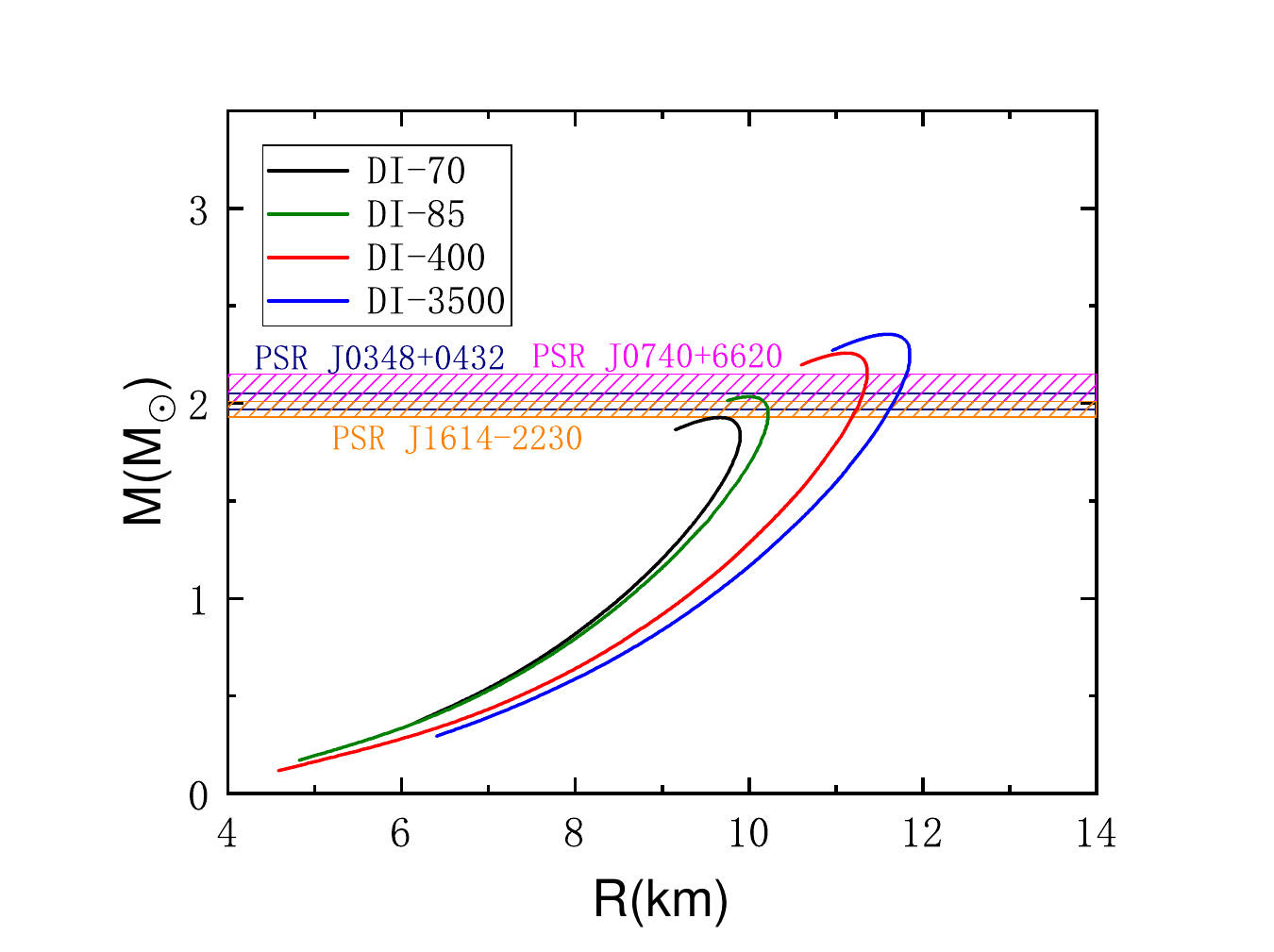}
	\caption{The mass-radius relation of static quark stars within the CIDDM model.
	The shaded regions correspond respectively to the observational constraints on PSR
	J1614-2230 (\citealt{2010Natur.467.1081D}), PSR J0348+0432 (\citealt{2013Sci...340..448A}), PSR J0740+6620 (\citealt{2021ApJ...915L..12F}), respectively.
    }
	\label{fig:mrstatic}
\end{figure}

%
As a baseline for the rotating configurations, 
we first calculate the static mass-radius relations of strange quark stars corresponding to the adopted CIDDM EOSs.
Figure~\ref{fig:mrstatic} shows the mass-radius relations of static strange quark stars for DI-70, DI-85, DI-400, and DI-3500.
The DI-70 and DI-85 EOSs and the sequences of mass-radius relation are relatively close, 
but DI-85 supports a higher maximum mass and corresponding radius, with $M_{\max}\sim2.03\,M_{\odot}$ and $R\sim10.01$~km, 
compared with $M_{\max}\sim1.93\,M_{\odot}$ and $R\sim9.68$~km for DI-70.
This behavior is consistent with the larger symmetry energy and the weaker confinement contribution associated with the DI-85 parameter set, resulting in a stiffer EOS.
The DI-3500 model, with its larger symmetry energy and smaller surface density, 
produces more massive configurations, 
with $M_{\max}\sim2.35\,M_{\odot}$ and $R\sim11.58$~km.

%
 \begin{figure*}[htbp]
    \centering
    \includegraphics[width=0.97\textwidth]{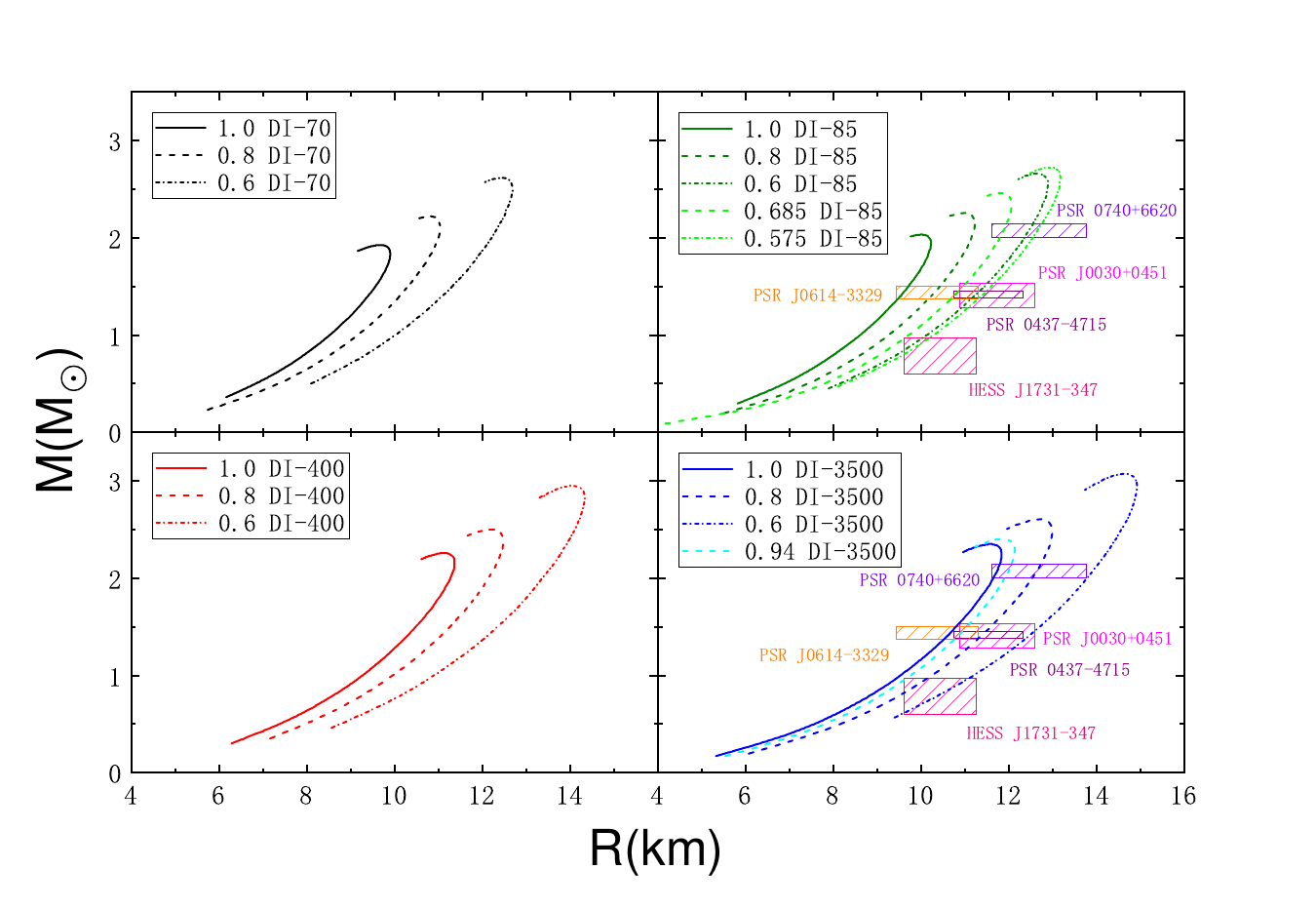}
    \caption{The mass-equatorial radius relations of rotating quark stars within the CIDDM model for DI-70, DI-85, DI-400, and DI-3500. 
   The results for $R_p/R_e=1.0$, $0.8$, and $0.6$ are shown as representative cases, while additional values of $R_p/R_e$ are included for DI-85 and DI-3500 to identify the deformation required to overlap the observational
constraints.
   The shaded regions correspond respectively to the observational constraints on PSR J0740+6620 (\citealt{2024ApJ...974..294S}), PSR J0030+0451 (\citealt{2024ApJ...961...62V}), PSR J0437-4715 (\citealt{2024ApJ...971L..20C}), PSR J0614-3329 (\citealt{2026arXiv260900965M}), and HESS J1731-347 (\citealt{2022NatAs...6.1444D}), respectively. 
   }
    \label{fig:mrrot}
\end{figure*}
Figure~\ref{fig:mrrot} shows the mass-equatorial radius relations of uniformly rotating strange quark stars for different values of the axis ratio $R_p/R_e$.
The case $R_p/R_e=1.0$ corresponds to the spherical, nonrotating limit, 
while decreasing $R_p/R_e$ represents increasingly rapid rotation and stronger centrifugal deformation.
For a given equilibrium sequence, a smaller \(R_p/R_e\) corresponds to a stronger rotational deformation and generally to a higher angular velocity, and shifts the mass-equatorial radius sequence toward larger masses and radii.
This reflects the additional centrifugal support provided by rotation, which allows the star to sustain a larger gravitational mass and produces an extended equatorial radius.
For the DI-85 sequence, the configuration with $R_p/R_e=0.6$ reaches a maximum mass of approximately $M\sim2.75\,M_{\odot}$, with a corresponding radius of about $R_e\sim12.5$ km.
At a fixed axis ratio, the relative behavior among the parameter sets remains similar to that found for static stars. 
DI-400 and DI-85 produce larger masses and radii than DI-70, 
whereas DI-3500 remains the most massive sequence. 
Rotation enhances the absolute stellar mass and size, while the EOS-dependent differences among the parameter sets remain evident.
To further determine the deformation required for the rotating sequences to overlap the observational mass-radius regions, additional equilibrium configurations with intermediate values of \(R_p/R_e\) were calculated.
We determine the range of polar-to-equatorial radius ratios for which the rotating quark-star sequences overlap the observational mass-radius regions including PSR J0740+6620, PSR J0030+0451, PSR J0437-4715, PSR J0614-3329, and HESS J1731-347.
For DI-85, values of $R_p/R_e$ in the range $0.575 \leq R_p/R_e \leq 0.685$ , and for DI-3500, values in the range $0.8 \leq R_p/R_e \leq 0.94$, 
allow the rotating quark-star sequences to overlap all the observational mass-radius regions considered in Figure~\ref{fig:mrrot}.
The observational constraints from other method, such as 4U 1702-429 ($M=1.9\pm0.3~M_\odot$ and $R=12.4\pm0.4$~km)~(\citealt{2017A&A...608A..31N}) 
can also be fulfilled.
These values characterize the rotational deformation required for a given EOS to satisfy the corresponding mass-radius constraints, rather than providing direct measurements of the spin-induced deformation of the observed pulsars.
The required rotational deformation depends strongly on the underlying quark-matter EOS: the DI-85 sequence requires substantially stronger deformation than the DI-3500 sequence to overlap the considered observational mass-radius regions.

\begin{figure}[hptb]
	\centering
	\includegraphics[width=0.5\textwidth]{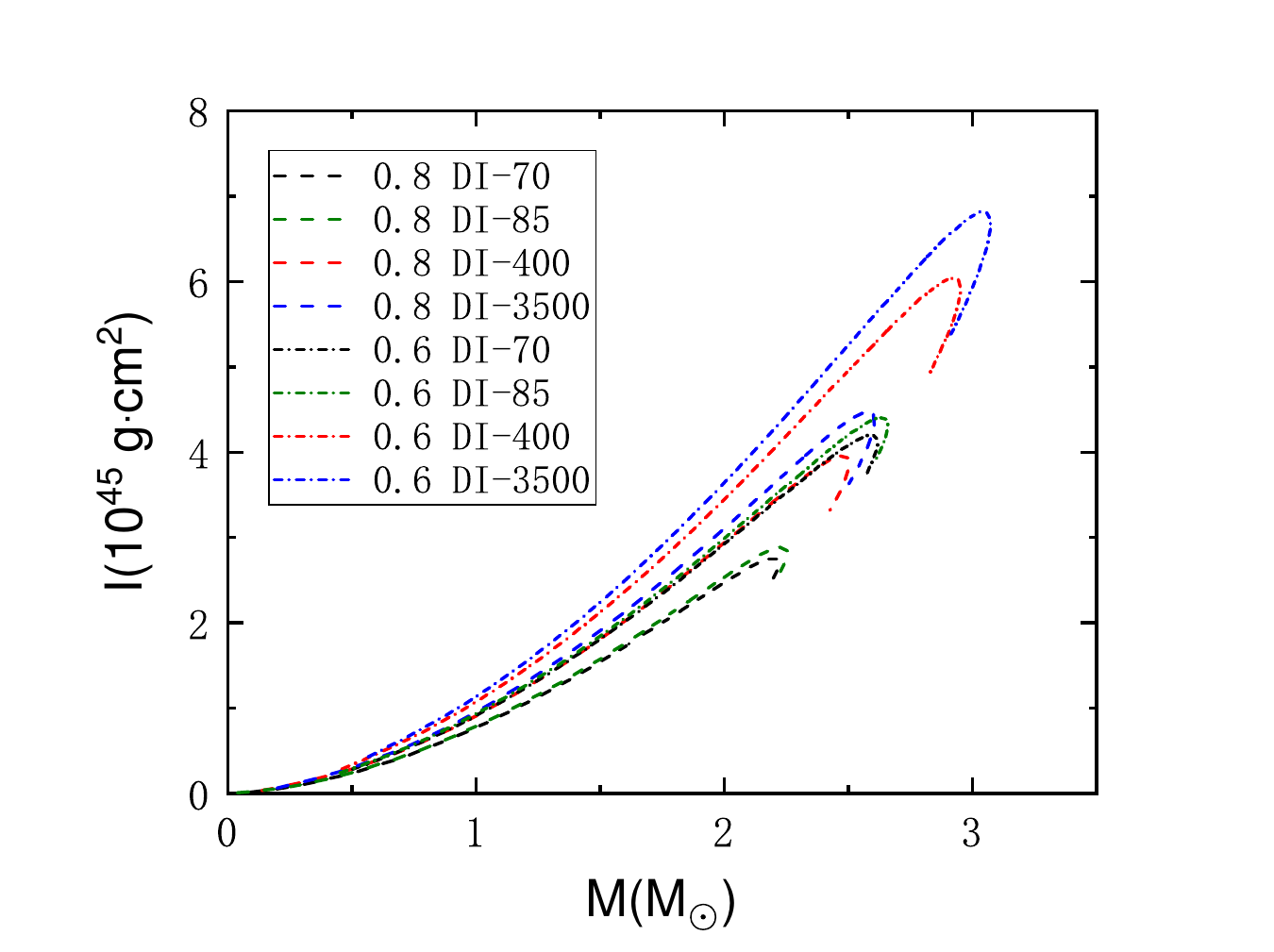}
	\caption{The moment of inertia-gravitational mass relations of rotating quark stars. 
   Results for $R_p/R_e$=0.8, and 0.6 are shown with different line styles. 
   }
	\label{fig:mi}
\end{figure}

Figure~\ref{fig:mi} presents the moment of inertia-€"mass relations for the rotating configurations with $R_p/R_e=0.8$ and 0.6.
At a fixed axis ratio, the DI-85 sequence generally exhibits a larger moment of inertia than DI-70, 
consistent with its larger stellar equatorial radius and mass supported by the stiffer EOS. 
In contrast, DI-3500 gives the largest moment of inertia over the corresponding mass range, 
reflecting it is supported by the stiffest EOS.
The increase in the moment of inertia reflects both the larger equatorial extent and the redistribution of mass induced by rotational deformation.
For a specific parameter set, decreasing $R_p/R_e$ from 0.8 to 0.6 increases the moment of inertia $I$ at a given gravitational mass.
The maximum mass and the corresponding maximum moment of inertia also shift toward larger values as the deformation (rotation) becomes stronger.
The comparison of the moment-of-inertia results shows that the symmetry-energy dependence identified in the mass-radius relation is also reflected in the moment of inertia distribution.

\begin{figure}[hptb]
	\centering
	\includegraphics[width=0.5\textwidth]{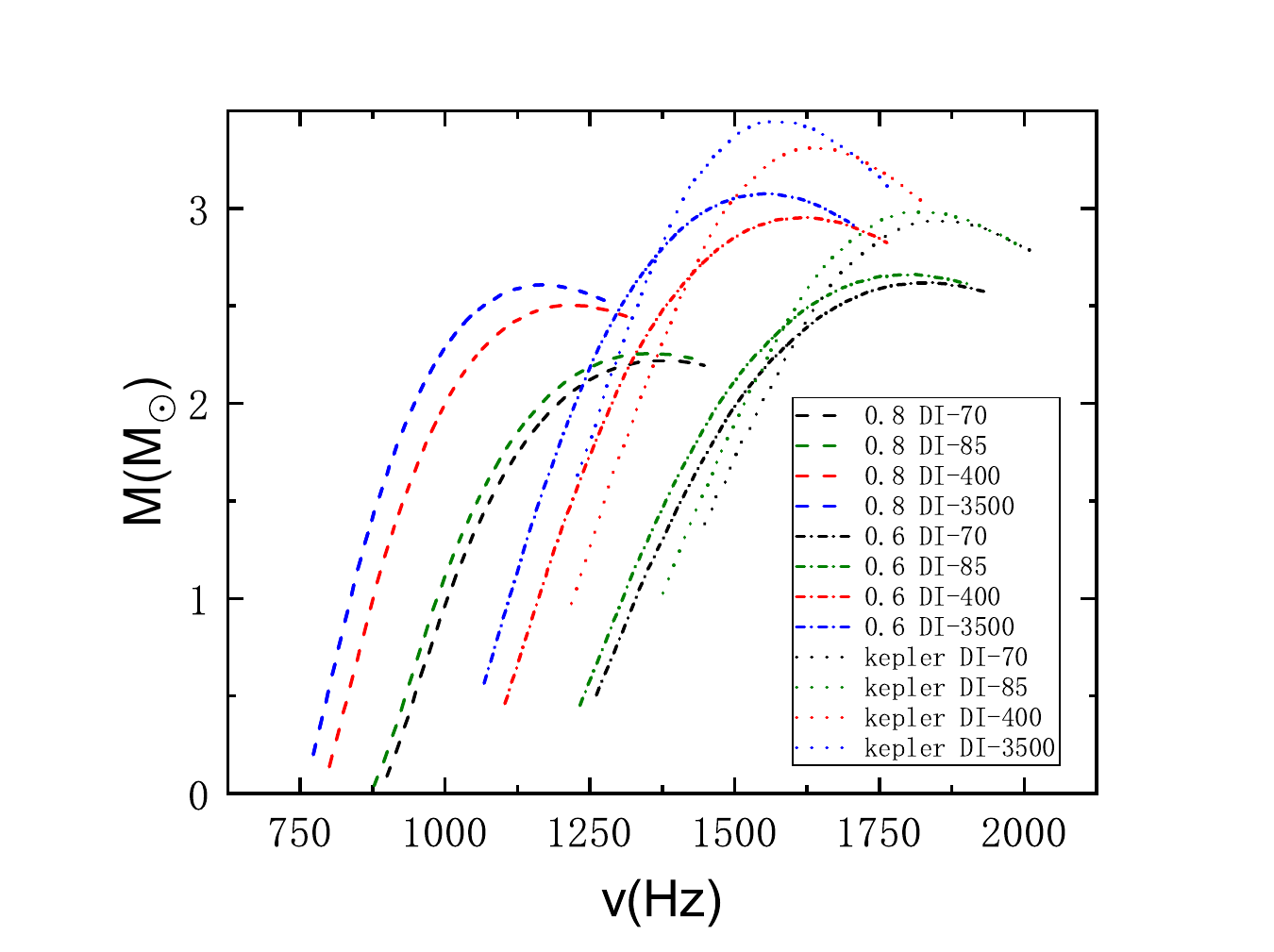}
	\caption{The gravitational mass-spin frequency relations of rotating quark stars within the CIDDM model, 
    computed for $R_p/R_e$=0.8, and 0.6.
    }
	\label{fig:mv}
\end{figure}

Figure~\ref{fig:mv} shows the gravitational mass as a function of spin frequency for the rotating strange quark-star sequences.
For $R_p/R_e=0.8$, all the DI-70, DI-85, DI-400, and DI-3500 sequences remain below their corresponding Keplerian limits.
While for $R_p/R_e=0.6$,  all the DI-70, DI-85, DI-400, and DI-3500 sequences intersect their corresponding Keplerian sequences.
DI-3500, which supports the most massive maximum mass, reaches the intersection point at a lower spin frequency $\nu$,
while the softest model, DI-70, reaches the intersection point with the fastest rotation.
Beyond these intersection points ($\nu_{R_p/R_e=0.6}(M)=f_{K}(M)$), the fixed-$R_p/R_e$ sequences extend into the region with spin frequencies exceeding the Keplerian frequency at the same gravitational mass, 
and such configurations are beyond the mass-shedding limit and therefore are not physically allowed.
The different Keplerian frequencies among the EOSs can be attributed to their different stiffnesses and stellar compactnesses.
In general, a softer EOS leads to a more compact stellar configuration and hence a higher Keplerian frequency.
Conversely, a larger symmetry energy associated with larger $D_I$ generally results in a stiffer EOS, which tends to reduce the Keplerian frequency with the same mass.
These results demonstrate that the rotational properties of strange quark stars are closely related to the stiffness of the underlying EOS.
\section{Conclusions and Discussions}
\label{sec:4}

In this work, we investigated how variations in the quark matter symmetry energy sector, 
within the CIDDM parameterization, are reflected in the properties of rotating strange quark stars.
By varying the isospin-dependent parameter $D_I$, we adopt a set of quark-matter EOSs with different symmetry-energy strengths 
and study their corresponding stellar configurations using relativistic stellar structure calculations.

For all the parameter sets, including the ones with moderate $D_I$ (DI-70, DI-85, and DI-400) and the one with extreme $D_I$ (DI-3500),
increasing $D_I$ leads to a larger quark-matter symmetry energy and a stiffer EOS. 
This behavior is reflected in the static stellar properties: 
the maximum mass and radius increase systematically from DI-70 to DI-400, while the extreme DI-3500 case shows a weaker incremental response, 
consistent with the tendency toward saturation found at very large symmetry-energy strengths.
The same behavior remains evident for rotating configurations, 
with the stiffer EOS producing more massive and more extended stars. 
The rotational response is also reflected in the moment of inertia, which is generally larger for stiffer EOSs.
Rotation provides substantial additional support against gravity and significantly increases both the maximum mass and the equatorial extent of strange quark stars. 
As the rotational deformation increases, the equilibrium configurations become more massive and oblate. 
The mass-shedding frequency, however, is closely related to the compactness of the star. 
The softer EOS produces more compact (larger $\frac{M}{R^3}$) configurations and can therefore reach a higher Keplerian frequency despite supporting a lower maximum mass. 
This behavior is observed for the DI-70 sequence, 
which has the lowest maximum mass but the highest limiting spin frequency among the parameter sets considered.
The DI-3500 case demonstrates that the stellar response cannot be attributed to the value of symmetry energy alone when the symmetry energy or $D_I$ becomes extremely large. 
The stellar response, including he maximum mass, equatorial radius, and moment of inertia, is sensitive to the quark-matter symmetry energy at moderate symmetry-energy strengths, 
while the response tends to saturate when the isospin-dependent interaction becomes extremely strong. 

Rotation makes the EOS-dependent differences in the macroscopic stellar properties more apparent and can bring otherwise incompatible quark-star sequences into the observational mass-radius regions.
With appropriate polar-to-equatorial radius ratios, a relatively soft EOS can also satisfy the recent observation constraints, the corresponding spin frequencies are of order several hundred Hz.
Overall, our results demonstrate that the microscopic isospin dependence of quark matter can leave measurable imprints on both the static and rotational properties of strange quark stars, 
suggesting that rotational observables may provide complementary probes of dense quark matter.

%
\section*{acknowledgments}
This work was supported in part by the National Natural Science Foundation of
China (Grant Nos. 12305148, 12505159, 12575134), 
Hebei Natural Science Foundation No. A2023203055,
the Shandong Provincial Natural Science Foundation, China under Grants Nos. ZR2023QA112, ZR2022JQ04,
and Fundamental Research Funds for the Central Universities under Grant No. 26CX03025A.

\bibliographystyle{aasjournalv7}
\bibliography{refs}

@ARTICLE{2005ApJ...629..969A,
       author = {{Alford}, Mark and {Braby}, Matt and {Paris}, Mark and {Reddy}, Sanjay},
        title = "{Hybrid Stars that Masquerade as Neutron Stars}",
      journal = {\apj},
         year = 2005,
        month = aug,
       volume = {629},
       number = {2},
        pages = {969-978},
          doi = {10.1086/430902},
archivePrefix = {arXiv},
       eprint = {nucl-th/0411016},
 primaryClass = {nucl-th},
       adsurl = {https://ui.adsabs.harvard.edu/abs/2005ApJ...629..969A}
}

@ARTICLE{2017PhRvL.119p1101A,
       author = {{Abbott}, B.~P. and {Abbott}, R. and {Abbott}, T.~D. and {Acernese}, F. and {Ackley}, K. and {Adams}, C. and {Adams}, T. and {Addesso}, P. and {Adhikari}, R.~X. and {Adya}, V.~B. and et al.},
        title = "{GW170817: Observation of Gravitational Waves from a Binary Neutron Star Inspiral}",
      journal = {\prl},
         year = 2017,
        month = oct,
       volume = {119},
       number = {16},
          eid = {161101},
        pages = {161101},
          doi = {10.1103/PhysRevLett.119.161101},
archivePrefix = {arXiv},
       eprint = {1710.05832},
 primaryClass = {gr-qc},
       adsurl = {https://ui.adsabs.harvard.edu/abs/2017PhRvL.119p1101A}
}

@ARTICLE{2018PhRvL.121p1101A,
       author = {{Abbott}, B.~P. and {Abbott}, R. and {Abbott}, T.~D. and {Acernese}, F. and {Ackley}, K. and {Adams}, C. and {Adams}, T. and {Addesso}, P. and {Adhikari}, R.~X. and {Adya}, V.~B. and et al.},
        title = "{GW170817: Measurements of Neutron Star Radii and Equation of State}",
      journal = {\prl},
         year = 2018,
        month = oct,
       volume = {121},
       number = {16},
          eid = {161101},
        pages = {161101},
          doi = {10.1103/PhysRevLett.121.161101},
archivePrefix = {arXiv},
       eprint = {1805.11581},
 primaryClass = {gr-qc},
       adsurl = {https://ui.adsabs.harvard.edu/abs/2018PhRvL.121p1101A}
}

@ARTICLE{2013Sci...340..448A,
       author = {{Antoniadis}, John and {Freire}, Paulo C.~C. and {Wex}, Norbert and {Tauris}, Thomas M. and {Lynch}, Ryan S. and {van Kerkwijk}, Marten H. and {Kramer}, Michael and {Bassa}, Cees and {Dhillon}, Vik S. and {Driebe}, Thomas and et al.},
        title = "{A Massive Pulsar in a Compact Relativistic Binary}",
      journal = {Science},
         year = 2013,
        month = apr,
       volume = {340},
       number = {6131},
        pages = {448},
          doi = {10.1126/science.1233232},
archivePrefix = {arXiv},
       eprint = {1304.6875},
 primaryClass = {astro-ph.HE},
       adsurl = {https://ui.adsabs.harvard.edu/abs/2013Sci...340..448A}
}

@ARTICLE{2018ApJS..235...37A,
       author = {{Arzoumanian}, Zaven and {Brazier}, Adam and {Burke-Spolaor}, Sarah and {Chamberlin}, Sydney and {Chatterjee}, Shami and {Christy}, Brian and {Cordes}, James M. and {Cornish}, Neil J. and {Crawford}, Fronefield and {Thankful Cromartie}, H. and et al.},
        title = "{The NANOGrav 11-year Data Set: High-precision Timing of 45 Millisecond Pulsars}",
      journal = {\apjs},
         year = 2018,
        month = apr,
       volume = {235},
       number = {2},
          eid = {37},
        pages = {37},
          doi = {10.3847/1538-4365/aab5b0},
archivePrefix = {arXiv},
       eprint = {1801.01837},
 primaryClass = {astro-ph.HE},
       adsurl = {https://ui.adsabs.harvard.edu/abs/2018ApJS..235...37A}
}

@ARTICLE{2018RPPh...81e6902B,
       author = {{Baym}, Gordon and {Hatsuda}, Tetsuo and {Kojo}, Toru and {Powell}, Philip D. and {Song}, Yifan and {Takatsuka}, Tatsuyuki},
        title = "{From hadrons to quarks in neutron stars: a review}",
      journal = {Reports on Progress in Physics},
         year = 2018,
        month = may,
       volume = {81},
       number = {5},
          eid = {056902},
        pages = {056902},
          doi = {10.1088/1361-6633/aaae14},
archivePrefix = {arXiv},
       eprint = {1707.04966},
 primaryClass = {astro-ph.HE},
       adsurl = {https://ui.adsabs.harvard.edu/abs/2018RPPh...81e6902B}
}

@ARTICLE{2016PrPNP..91..203B,
       author = {{Baldo}, M. and {Burgio}, G.~F.},
        title = "{The nuclear symmetry energy}",
      journal = {Progress in Particle and Nuclear Physics},
         year = 2016,
        month = nov,
       volume = {91},
        pages = {203-258},
          doi = {10.1016/j.ppnp.2016.06.006},
archivePrefix = {arXiv},
       eprint = {1606.08838},
 primaryClass = {nucl-th},
       adsurl = {https://ui.adsabs.harvard.edu/abs/2016PrPNP..91..203B}
}

@ARTICLE{1994ApJ...422..227C,
       author = {{Cook}, Gregory B. and {Shapiro}, Stuart L. and {Teukolsky}, Saul A.},
        title = "{Rapidly Rotating Polytropes in General Relativity}",
      journal = {\apj},
         year = 1994,
        month = feb,
       volume = {422},
        pages = {227},
          doi = {10.1086/173721},
       adsurl = {https://ui.adsabs.harvard.edu/abs/1994ApJ...422..227C}
}

@ARTICLE{2025RvMP...97d5007C,
       author = {{Chatziioannou}, Katerina and {Cromartie}, H. Thankful and {Gandolfi}, Stefano and {Tews}, Ingo and {Radice}, David and {Steiner}, Andrew W. and {Watts}, Anna L.},
        title = "{Neutron stars and the dense matter equation of state}",
      journal = {Reviews of Modern Physics},
         year = 2025,
        month = oct,
       volume = {97},
       number = {4},
          eid = {045007},
        pages = {045007},
          doi = {10.1103/ymsq-cfcw},
archivePrefix = {arXiv},
       eprint = {2407.11153},
 primaryClass = {nucl-th},
       adsurl = {https://ui.adsabs.harvard.edu/abs/2025RvMP...97d5007C}
}

@ARTICLE{2017arXiv170804433C,
       author = {{Chen}, Lie-Wen},
        title = "{The symmetry energy in nucleon and quark matter}",
      journal = {arXiv e-prints},
         year = 2017,
        month = aug,
          eid = {arXiv:1708.04433},
        pages = {arXiv:1708.04433},
          doi = {10.48550/arXiv.1708.04433},
archivePrefix = {arXiv},
       eprint = {1708.04433},
 primaryClass = {nucl-th},
       adsurl = {https://ui.adsabs.harvard.edu/abs/2017arXiv170804433C}
}

@ARTICLE{2024ApJ...971L..20C,
       author = {{Choudhury}, Devarshi and {Salmi}, Tuomo and {Vinciguerra}, Serena and {Riley}, Thomas E. and {Kini}, Yves and {Watts}, Anna L. and {Dorsman}, Bas and {Bogdanov}, Slavko and {Guillot}, Sebastien and {Ray}, Paul S. and et al.},
        title = "{A NICER View of the Nearest and Brightest Millisecond Pulsar: PSR J0437─4715}",
      journal = {\apjl},
         year = 2024,
        month = aug,
       volume = {971},
       number = {1},
          eid = {L20},
        pages = {L20},
          doi = {10.3847/2041-8213/ad5a6f},
archivePrefix = {arXiv},
       eprint = {2407.06789},
 primaryClass = {astro-ph.HE},
       adsurl = {https://ui.adsabs.harvard.edu/abs/2024ApJ...971L..20C}
}

@ARTICLE{2014ApJ...780..135C,
       author = {{Chu}, Peng-Cheng and {Chen}, Lie-Wen},
        title = "{Quark Matter Symmetry Energy and Quark Stars}",
      journal = {\apj},
         year = 2014,
        month = jan,
       volume = {780},
       number = {2},
          eid = {135},
        pages = {135},
          doi = {10.1088/0004-637X/780/2/135},
archivePrefix = {arXiv},
       eprint = {1212.1388},
 primaryClass = {astro-ph.SR},
       adsurl = {https://ui.adsabs.harvard.edu/abs/2014ApJ...780..135C}
}

@ARTICLE{2026EPJC...86..531C,
       author = {{Chu}, Peng-Cheng and {Liu}, Ke and {Wang}, Jiao-Jiao and {Ju}, Min and {Liu}, He and {Liu}, Hong-Ming and {Li}, Xiao-Hua and {Wu}, Xu-Hao and {Zhang}, Xiao-Min and {Zhou}, Ying},
        title = "{Strange quark matter and quark stars in the confined-isospin-density-dependent-mass model with vector interactions}",
      journal = {European Physical Journal C},
         year = 2026,
        month = may,
       volume = {86},
       number = {5},
          eid = {531},
        pages = {531},
          doi = {10.1140/epjc/s10052-026-15789-8},
       adsurl = {https://ui.adsabs.harvard.edu/abs/2026EPJC...86..531C}
}

@ARTICLE{2020NatAs...4...72C,
       author = {{Cromartie}, H.~T. and {Fonseca}, E. and {Ransom}, S.~M. and {Demorest}, P.~B. and {Arzoumanian}, Z. and {Blumer}, H. and {Brook}, P.~R. and {DeCesar}, M.~E. and {Dolch}, T. and {Ellis}, J.~A. and et al.},
        title = "{Relativistic Shapiro delay measurements of an extremely massive millisecond pulsar}",
      journal = {Nature Astronomy},
         year = 2020,
        month = jan,
       volume = {4},
        pages = {72-76},
          doi = {10.1038/s41550-019-0880-2},
archivePrefix = {arXiv},
       eprint = {1904.06759},
 primaryClass = {astro-ph.HE},
       adsurl = {https://ui.adsabs.harvard.edu/abs/2020NatAs...4...72C}
}

@ARTICLE{2010Natur.467.1081D,
       author = {{Demorest}, P.~B. and {Pennucci}, T. and {Ransom}, S.~M. and {Roberts}, M.~S.~E. and {Hessels}, J.~W.~T.},
        title = "{A two-solar-mass neutron star measured using Shapiro delay}",
      journal = {\nat},
         year = 2010,
        month = oct,
       volume = {467},
       number = {7319},
        pages = {1081-1083},
          doi = {10.1038/nature09466},
archivePrefix = {arXiv},
       eprint = {1010.5788},
 primaryClass = {astro-ph.HE},
       adsurl = {https://ui.adsabs.harvard.edu/abs/2010Natur.467.1081D}
}

@ARTICLE{2010JPhG...37h3101D,
       author = {{Di Toro}, M. and {Baran}, V. and {Colonna}, M. and {Greco}, V.},
        title = "{TOPICAL REVIEW:  Probing the nuclear symmetry energy with heavy-ion collisions}",
      journal = {Journal of Physics G Nuclear Physics},
         year = 2010,
        month = aug,
       volume = {37},
       number = {8},
          eid = {083101},
        pages = {083101},
          doi = {10.1088/0954-3899/37/8/083101},
archivePrefix = {arXiv},
       eprint = {1003.2957},
 primaryClass = {nucl-th},
       adsurl = {https://ui.adsabs.harvard.edu/abs/2010JPhG...37h3101D}
}

@ARTICLE{2022NatAs...6.1444D,
       author = {{Doroshenko}, Victor and {Suleimanov}, Valery and {P{\"u}hlhofer}, Gerd and {Santangelo}, Andrea},
        title = "{A strangely light neutron star within a supernova remnant}",
      journal = {Nature Astronomy},
         year = 2022,
        month = dec,
       volume = {6},
        pages = {1444-1451},
          doi = {10.1038/s41550-022-01800-1},
       adsurl = {https://ui.adsabs.harvard.edu/abs/2022NatAs...6.1444D}
}

@ARTICLE{1981ZPhyC...9..271F,
       author = {{Fowler}, G.~N. and {Raha}, S. and {Weiner}, R.~M.},
        title = "{Confinement and phase transitions}",
      journal = {Zeitschrift fur Physik C Particles and Fields},
         year = 1981,
        month = jun,
       volume = {9},
       number = {2},
        pages = {271-273},
          doi = {10.1007/BF01410668},
       adsurl = {https://ui.adsabs.harvard.edu/abs/1981ZPhyC...9..271F}
}

@ARTICLE{2021ApJ...915L..12F,
       author = {{Fonseca}, E. and {Cromartie}, H.~T. and {Pennucci}, T.~T. and {Ray}, P.~S. and {Kirichenko}, A. Yu. and {Ransom}, S.~M. and {Demorest}, P.~B. and {Stairs}, I.~H. and {Arzoumanian}, Z. and {Guillemot}, L. and et al.},
        title = "{Refined Mass and Geometric Measurements of the High-mass PSR J0740+6620}",
      journal = {\apjl},
         year = 2021,
        month = jul,
       volume = {915},
       number = {1},
          eid = {L12},
        pages = {L12},
          doi = {10.3847/2041-8213/ac03b8},
archivePrefix = {arXiv},
       eprint = {2104.00880},
 primaryClass = {astro-ph.HE},
       adsurl = {https://ui.adsabs.harvard.edu/abs/2021ApJ...915L..12F}
}

@ARTICLE{1967ApJ...150.1005H,
       author = {{Hartle}, James B.},
        title = "{Slowly Rotating Relativistic Stars. I. Equations of Structure}",
      journal = {\apj},
         year = 1967,
        month = dec,
       volume = {150},
        pages = {1005},
          doi = {10.1086/149400},
       adsurl = {https://ui.adsabs.harvard.edu/abs/1967ApJ...150.1005H}
}

@ARTICLE{1989MNRAS.237..355K,
       author = {{Komatsu}, Hidemi and {Eriguchi}, Yoshiharu and {Hachisu}, Izumi},
        title = "{Rapidly rotating general relativistic stars. I - Numerical method and its application to uniformly rotating polytropes}",
      journal = {\mnras},
         year = 1989,
        month = mar,
       volume = {237},
        pages = {355-379},
          doi = {10.1093/mnras/237.2.355},
       adsurl = {https://ui.adsabs.harvard.edu/abs/1989MNRAS.237..355K}
}

@ARTICLE{2001ApJ...550..426L,
       author = {{Lattimer}, J.~M. and {Prakash}, M.},
        title = "{Neutron Star Structure and the Equation of State}",
      journal = {\apj},
         year = 2001,
        month = mar,
       volume = {550},
       number = {1},
        pages = {426-442},
          doi = {10.1086/319702},
archivePrefix = {arXiv},
       eprint = {astro-ph/0002232},
 primaryClass = {astro-ph},
       adsurl = {https://ui.adsabs.harvard.edu/abs/2001ApJ...550..426L}
}

@ARTICLE{2005ApJ...629..979L,
       author = {{Lattimer}, James M. and {Schutz}, Bernard F.},
        title = "{Constraining the Equation of State with Moment of Inertia Measurements}",
      journal = {\apj},
         year = 2005,
        month = aug,
       volume = {629},
       number = {2},
        pages = {979-984},
          doi = {10.1086/431543},
archivePrefix = {arXiv},
       eprint = {astro-ph/0411470},
 primaryClass = {astro-ph},
       adsurl = {https://ui.adsabs.harvard.edu/abs/2005ApJ...629..979L}
}

@ARTICLE{2004Sci...304..536L,
       author = {{Lattimer}, J.~M. and {Prakash}, M.},
        title = "{The Physics of Neutron Stars}",
      journal = {Science},
         year = 2004,
        month = apr,
       volume = {304},
       number = {5670},
        pages = {536-542},
          doi = {10.1126/science.1090720},
archivePrefix = {arXiv},
       eprint = {astro-ph/0405262},
 primaryClass = {astro-ph},
       adsurl = {https://ui.adsabs.harvard.edu/abs/2004Sci...304..536L}
}

@ARTICLE{2025ApJ...995...60M,
       author = {{Mauviard}, Lucien and {Guillot}, Sebastien and {Salmi}, Tuomo and {Choudhury}, Devarshi and {Dorsman}, Bas and {Gonz{\'a}lez-Caniulef}, Denis and {Hoogkamer}, Mariska and {Huppenkothen}, Daniela and {Kazantsev}, Christine and {Kini}, Yves and et al.},
        title = "{A NICER View of the 1.4 M$_{{\ensuremath{\odot}}}$ Edge-on Pulsar PSR J0614-3329}",
      journal = {\apj},
         year = 2025,
        month = dec,
       volume = {995},
       number = {1},
          eid = {60},
        pages = {60},
          doi = {10.3847/1538-4357/ae145d},
archivePrefix = {arXiv},
       eprint = {2506.14883},
 primaryClass = {astro-ph.HE},
       adsurl = {https://ui.adsabs.harvard.edu/abs/2025ApJ...995...60M}
}

@ARTICLE{2019ApJ...887L..24M,
       author = {{Miller}, M.~C. and {Lamb}, F.~K. and {Dittmann}, A.~J. and {Bogdanov}, S. and {Arzoumanian}, Z. and {Gendreau}, K.~C. and {Guillot}, S. and {Harding}, A.~K. and {Ho}, W.~C.~G. and {Lattimer}, J.~M. and et al.},
        title = "{PSR J0030+0451 Mass and Radius from NICER Data and Implications for the Properties of Neutron Star Matter}",
      journal = {\apjl},
         year = 2019,
        month = dec,
       volume = {887},
       number = {1},
          eid = {L24},
        pages = {L24},
          doi = {10.3847/2041-8213/ab50c5},
archivePrefix = {arXiv},
       eprint = {1912.05705},
 primaryClass = {astro-ph.HE},
       adsurl = {https://ui.adsabs.harvard.edu/abs/2019ApJ...887L..24M}
}

@ARTICLE{2021ApJ...918L..28M,
       author = {{Miller}, M.~C. and {Lamb}, F.~K. and {Dittmann}, A.~J. and {Bogdanov}, S. and {Arzoumanian}, Z. and {Gendreau}, K.~C. and {Guillot}, S. and {Ho}, W.~C.~G. and {Lattimer}, J.~M. and {Loewenstein}, M. and et al.},
        title = "{The Radius of PSR J0740+6620 from NICER and XMM-Newton Data}",
      journal = {\apjl},
         year = 2021,
        month = sep,
       volume = {918},
       number = {2},
          eid = {L28},
        pages = {L28},
          doi = {10.3847/2041-8213/ac089b},
archivePrefix = {arXiv},
       eprint = {2105.06979},
 primaryClass = {astro-ph.HE},
       adsurl = {https://ui.adsabs.harvard.edu/abs/2021ApJ...918L..28M}
}

@ARTICLE{2026arXiv260900965M,
       author = {{Miller}, M.~C. and {Dittmann}, A.~J. and {Holt}, I.~M. and {Lamb}, F.~K. and {Chirenti}, C. and {Arzoumanian}, Z. and {Berteaud}, J. and {Bogdanov}, S. and {Gendreau}, K.~C. and {Harding}, A.~K. and et al.},
        title = "{The Radius of the Neutron Star PSR J0614-3329 from NICER Data}",
      journal = {arXiv e-prints},
         year = 2026,
        month = sep,
          eid = {arXiv:2609.00965},
        pages = {arXiv:2609.00965},
          doi = {10.48550/arXiv.2609.00965},
archivePrefix = {arXiv},
       eprint = {2609.00965},
 primaryClass = {astro-ph.HE},
       adsurl = {https://ui.adsabs.harvard.edu/abs/2026arXiv260900965M}
}

@ARTICLE{2017A&A...608A..31N,
       author = {{N{\"a}ttil{\"a}}, J. and {Miller}, M.~C. and {Steiner}, A.~W. and {Kajava}, J.~J.~E. and {Suleimanov}, V.~F. and {Poutanen}, J.},
        title = "{Neutron star mass and radius measurements from atmospheric model fits to X-ray burst cooling tail spectra}",
      journal = {\aap},
         year = 2017,
        month = dec,
       volume = {608},
          eid = {A31},
        pages = {A31},
          doi = {10.1051/0004-6361/201731082},
archivePrefix = {arXiv},
       eprint = {1709.09120},
 primaryClass = {astro-ph.HE},
       adsurl = {https://ui.adsabs.harvard.edu/abs/2017A&A...608A..31N}
}

@ARTICLE{2008PhRvC..77f5807P,
       author = {{Peng}, G.~X. and {Li}, A. and {Lombardo}, U.},
        title = "{Deconfinement phase transition in hybrid neutron stars from the Brueckner theory with three-body forces and a quark model with chiral mass scaling}",
      journal = {\prc},
         year = 2008,
        month = jun,
       volume = {77},
       number = {6},
          eid = {065807},
        pages = {065807},
          doi = {10.1103/PhysRevC.77.065807},
archivePrefix = {arXiv},
       eprint = {0807.0200},
 primaryClass = {astro-ph},
       adsurl = {https://ui.adsabs.harvard.edu/abs/2008PhRvC..77f5807P}
}

@ARTICLE{2006PhLB..633..314P,
       author = {{Peng}, G.~X. and {Wen}, X.~J. and {Chen}, Y.~D.},
        title = "{New solutions for the color flavor locked strangelets}",
      journal = {Physics Letters B},
         year = 2006,
        month = feb,
       volume = {633},
       number = {2-3},
        pages = {314-318},
          doi = {10.1016/j.physletb.2005.11.081},
archivePrefix = {arXiv},
       eprint = {hep-ph/0512112},
 primaryClass = {hep-ph},
       adsurl = {https://ui.adsabs.harvard.edu/abs/2006PhLB..633..314P}
}

@ARTICLE{2017LRR....20....7P,
       author = {{Paschalidis}, Vasileios and {Stergioulas}, Nikolaos},
        title = "{Rotating stars in relativity}",
      journal = {Living Reviews in Relativity},
         year = 2017,
        month = dec,
       volume = {20},
       number = {1},
          eid = {7},
        pages = {7},
          doi = {10.1007/s41114-017-0008-x},
archivePrefix = {arXiv},
       eprint = {1612.03050},
 primaryClass = {astro-ph.HE},
       adsurl = {https://ui.adsabs.harvard.edu/abs/2017LRR....20....7P}
}

@ARTICLE{2021ApJ...918L..27R,
       author = {{Riley}, Thomas E. and {Watts}, Anna L. and {Ray}, Paul S. and {Bogdanov}, Slavko and {Guillot}, Sebastien and {Morsink}, Sharon M. and {Bilous}, Anna V. and {Arzoumanian}, Zaven and {Choudhury}, Devarshi and {Deneva}, Julia S. and et al.},
        title = "{A NICER View of the Massive Pulsar PSR J0740+6620 Informed by Radio Timing and XMM-Newton Spectroscopy}",
      journal = {\apjl},
         year = 2021,
        month = sep,
       volume = {918},
       number = {2},
          eid = {L27},
        pages = {L27},
          doi = {10.3847/2041-8213/ac0a81},
archivePrefix = {arXiv},
       eprint = {2105.06980},
 primaryClass = {astro-ph.HE},
       adsurl = {https://ui.adsabs.harvard.edu/abs/2021ApJ...918L..27R}
}

@ARTICLE{2019ApJ...887L..21R,
       author = {{Riley}, T.~E. and {Watts}, A.~L. and {Bogdanov}, S. and {Ray}, P.~S. and {Ludlam}, R.~M. and {Guillot}, S. and {Arzoumanian}, Z. and {Baker}, C.~L. and {Bilous}, A.~V. and {Chakrabarty}, D. and et al.},
        title = "{A NICER View of PSR J0030+0451: Millisecond Pulsar Parameter Estimation}",
      journal = {\apjl},
         year = 2019,
        month = dec,
       volume = {887},
       number = {1},
          eid = {L21},
        pages = {L21},
          doi = {10.3847/2041-8213/ab481c},
archivePrefix = {arXiv},
       eprint = {1912.05702},
 primaryClass = {astro-ph.HE},
       adsurl = {https://ui.adsabs.harvard.edu/abs/2019ApJ...887L..21R}
}

@ARTICLE{2024ApJ...974..294S,
       author = {{Salmi}, Tuomo and {Choudhury}, Devarshi and {Kini}, Yves and {Riley}, Thomas E. and {Vinciguerra}, Serena and {Watts}, Anna L. and {Wolff}, Michael T. and {Arzoumanian}, Zaven and {Bogdanov}, Slavko and {Chakrabarty}, Deepto and et al.},
        title = "{The Radius of the High-mass Pulsar PSR J0740+6620 with 3.6 yr of NICER Data}",
      journal = {\apj},
         year = 2024,
        month = oct,
       volume = {974},
       number = {2},
          eid = {294},
        pages = {294},
          doi = {10.3847/1538-4357/ad5f1f},
archivePrefix = {arXiv},
       eprint = {2406.14466},
 primaryClass = {astro-ph.HE},
       adsurl = {https://ui.adsabs.harvard.edu/abs/2024ApJ...974..294S}
}

@ARTICLE{2024ApJ...976...58S,
       author = {{Salmi}, Tuomo and {Deneva}, Julia S. and {Ray}, Paul S. and {Watts}, Anna L. and {Choudhury}, Devarshi and {Kini}, Yves and {Vinciguerra}, Serena and {Cromartie}, H. Thankful and {Wolff}, Michael T. and {Arzoumanian}, Zaven and et al.},
        title = "{A NICER View of PSR J1231{\ensuremath{-}}1411: A Complex Case}",
      journal = {\apj},
         year = 2024,
        month = nov,
       volume = {976},
       number = {1},
          eid = {58},
        pages = {58},
          doi = {10.3847/1538-4357/ad81d2},
archivePrefix = {arXiv},
       eprint = {2409.14923},
 primaryClass = {astro-ph.HE},
       adsurl = {https://ui.adsabs.harvard.edu/abs/2024ApJ...976...58S}
}

@ARTICLE{2005PhR...411..325S,
       author = {{Steiner}, A.~W. and {Prakash}, M. and {Lattimer}, J.~M. and {Ellis}, P.~J.},
        title = "{Isospin asymmetry in nuclei and neutron stars [review article]}",
      journal = {\physrep},
         year = 2005,
        month = jun,
       volume = {411},
       number = {6},
        pages = {325-375},
          doi = {10.1016/j.physrep.2005.02.004},
archivePrefix = {arXiv},
       eprint = {nucl-th/0410066},
 primaryClass = {nucl-th},
       adsurl = {https://ui.adsabs.harvard.edu/abs/2005PhR...411..325S}
}

@ARTICLE{1995ApJ...444..306S,
       author = {{Stergioulas}, Nikolaos and {Friedman}, John L.},
        title = "{Comparing Models of Rapidly Rotating Relativistic Stars Constructed by Two Numerical Methods}",
      journal = {\apj},
         year = 1995,
        month = may,
       volume = {444},
        pages = {306},
          doi = {10.1086/175605},
archivePrefix = {arXiv},
       eprint = {astro-ph/9411032},
 primaryClass = {astro-ph},
       adsurl = {https://ui.adsabs.harvard.edu/abs/1995ApJ...444..306S}
}

@ARTICLE{2024ApJ...961...62V,
       author = {{Vinciguerra}, Serena and {Salmi}, Tuomo and {Watts}, Anna L. and {Choudhury}, Devarshi and {Riley}, Thomas E. and {Ray}, Paul S. and {Bogdanov}, Slavko and {Kini}, Yves and {Guillot}, Sebastien and {Chakrabarty}, Deepto and et al.},
        title = "{An Updated Mass-Radius Analysis of the 2017-2018 NICER Data Set of PSR J0030+0451}",
      journal = {\apj},
         year = 2024,
        month = jan,
       volume = {961},
       number = {1},
          eid = {62},
        pages = {62},
          doi = {10.3847/1538-4357/acfb83},
archivePrefix = {arXiv},
       eprint = {2308.09469},
 primaryClass = {astro-ph.HE},
       adsurl = {https://ui.adsabs.harvard.edu/abs/2024ApJ...961...62V}
}

@ARTICLE{2005PrPNP..54..193W,
       author = {{Weber}, F.},
        title = "{Strange quark matter and compact stars}",
      journal = {Progress in Particle and Nuclear Physics},
         year = 2005,
        month = mar,
       volume = {54},
       number = {1},
        pages = {193-288},
          doi = {10.1016/j.ppnp.2004.07.001},
archivePrefix = {arXiv},
       eprint = {astro-ph/0407155},
 primaryClass = {astro-ph},
       adsurl = {https://ui.adsabs.harvard.edu/abs/2005PrPNP..54..193W}
}

@ARTICLE{1984PhRvD..30..272W,
       author = {{Witten}, Edward},
        title = "{Cosmic separation of phases}",
      journal = {\prd},
         year = 1984,
        month = jul,
       volume = {30},
       number = {2},
        pages = {272-285},
          doi = {10.1103/PhysRevD.30.272},
       adsurl = {https://ui.adsabs.harvard.edu/abs/1984PhRvD..30..272W}
}

@ARTICLE{2026A&A...706A.132W,
       author = {{Wu}, Xuhao and {Bao}, Shishao and {Ju}, Min and {Hu}, Jinniu and {Shen}, Hong},
        title = "{Symmetry energy effect on rotating neutron stars}",
      journal = {\aap},
         year = 2026,
        month = feb,
       volume = {706},
          eid = {A132},
        pages = {A132},
          doi = {10.1051/0004-6361/202452766},
       adsurl = {https://ui.adsabs.harvard.edu/abs/2026A&A...706A.132W}
}
\end{document}